\documentclass[11pt,a4paper]{article}

\pdfoutput=1

\usepackage{comment}
\usepackage{andocap}

\usepackage{physics}
\usepackage{float}
\usepackage{xcolor}
\usepackage{appendix}

\usepackage{graphicx}
\usepackage[margin=1in]{geometry}

\newcommand{\be}{\begin{equation}}
\newcommand{\ee}{\end{equation}}
\newcommand{\bea}{\begin{eqnarray}}

\newcommand{\eea}{\end{eqnarray}}

\newcommand{\MP}{M_\text{P}}

\title{\centering Starobinsky Natural$^2$ Inflation}

\author[a]{M. Curia,}
\author[a,b]{L. Delle Rose,}
\author[a]{M. De Vito}
\author[c]{and A. Racioppi}

\affiliation[a]{Dipartimento di Fisica, Università della Calabria, Arcavacata di Rende, 87036, Cosenza, Italy}

\affiliation[b]{INFN, Gruppo Collegato di Cosenza, Arcavacata di Rende, 87036, Cosenza, Italy}

\affiliation[c]{National Institute of Chemical Physics and Biophysics, R\"avala 10, 10143 Tallinn, Estonia}

\emailAdd{curiamario851@gmail.com}
\emailAdd{luigi.dellerose@unical.it}
\emailAdd{mattia.devito04@gmail.com}
\emailAdd{antonio.racioppi@kbfi.ee}

\abstract{We study a new realization of natural inflation in which both the inflaton potential and its non-minimal coupling to gravity are built from the same periodic function: the potential is the square of the natural inflation one, while the non-minimal coupling is linear in it. Such a construction belongs to the class of $\xi$-attractors, which reproduces the predictions of Starobinsky inflation at strong coupling regardless of the value of the periodicity scale. Additionally, the $\eta$-problem affecting natural inflation with a sub-Planckian periodicity scale is avoided when the non-minimal coupling is large enough. Remarkably, agreement with data is achieved also with a sub-Planckian periodicity scale and non-minimal couplings of a few tens.}
\begin{document}
\maketitle

\section{Introduction}\label{sec:intro}

The $\Lambda$CDM model, the standard model of cosmology, rests on the cosmological principle, i.e. on the assumption that the Universe is homogeneous and isotropic on large scales, which is strongly supported by observations (e.g. \cite{Planck:2018vyg,BOSS:2016wmc,2DFGRS:2001zay}). Explaining such homogeneity, together with the near-flat geometry of the Universe, requires a mechanism acting in the very early Universe, the most compelling one being a brief phase of accelerated expansion, i.e. \emph{inflation}~\cite{Starobinsky:1980te,Guth:1980zm,Linde:1981mu,Albrecht:1982wi}. 

In its simplest realization, inflation is driven by the potential energy of a scalar field, the \emph{inflaton}. Unfortunately, most of the simplest minimally coupled models are either ruled out or strongly disfavored by current data \cite{Planck:2018jri,BICEP:2021xfz,AtacamaCosmologyTelescope:2025nti}. Among these is \emph{natural inflation} \cite{Freese:1990rb}, in which the inflaton is a pseudo-Nambu-Goldstone boson with a periodic potential, whose flatness is protected by a discrete shift symmetry, reducing the need for fine-tuning. However, the original model is in tension with observations and requires a trans-Planckian periodicity scale in order to avoid the $\eta$-problem (e.g. \cite{Pajer:2013fsa} and refs. therein), which prompted numerous extensions (e.g. \cite{Kim:2004rp,Visinelli:2011jy,Czerny:2014wza,Czerny:2014xja,Croon:2014dma,Achucarro:2015rfa,Ferreira:2018nav,Antoniadis:2018yfq,Salvio:2019wcp,Simeon:2020lkd,McDonough:2020gmn,Reyimuaji:2020goi,Salvio:2021lka,Salvio:2022mld,Bostan:2022swq,Salvio:2023cry,Mukuno:2024yoa,Racioppi:2024zva,Racioppi:2025pim,Lorenzoni:2024krn,Michelotti:2024bbc,Bostan:2025vkt,Bostan:2025zdt,ZentenoGatica:2026pbf,Kraiko:2026nas,Reyes:2026kzp} and refs. therein).

A possible solution is to couple the inflaton non-minimally to gravity (e.g. \cite{Jarv:2016sow} and refs. therein). Among the best-known constructions are the $\xi$-attractors \cite{Kallosh:2013tua,Galante:2014ifa}, whose simplest realization is Higgs inflation \cite{Bezrukov:2007ep}. In $\xi$-attractors the Jordan frame potential is the square of the non-minimal coupling function, and the predictions of Starobinsky inflation \cite{Starobinsky:1980te} are recovered in the strong coupling limit, regardless of the shape of such a function. Natural inflation with periodic non-minimal couplings has already been studied in the past \cite{Ferreira:2018nav,Simeon:2020lkd}: a coupling to the Ricci scalar proportional to the potential improves the agreement with data, down to a periodicity scale close to the Planck mass \cite{Ferreira:2018nav}, while a sub-Planckian periodicity scale has been achieved by adding a non-minimal coupling to the kinetic term \cite{Simeon:2020lkd}.

The purpose of this work is to investigate whether, with only a non-minimal coupling to the Ricci scalar, the $\xi$-attractor structure is enough to rescue natural inflation with a sub-Planckian periodicity scale. To this end, we combine natural inflation and $\xi$-attractors in a very simple way, by choosing a non-minimal coupling function with the shape of the natural inflation potential, so that the Jordan frame potential is the square of the natural inflation one. We study such a scenario, dubbed Starobinsky natural$^2$ inflation, beyond the strong coupling limit, investigating also how the periodicity, which bounds the plateau, modifies the predictions.

This article is organized as follows. In Section \ref{sec:model} we introduce the model and derive its approximate analytical predictions. In Section \ref{sec:results} we present the numerical results. Finally, in Section \ref{sec:conclusion} we draw our conclusions. Appendix \ref{app:full} collects the full expressions of the slow-roll parameters.

%%%%%%%%%%%%%%%%%%%%%%%%%%%%%%%%%%%%%%%%%%%%%%%%%%%%%%%%%%%%%%%%%%%%%%%%%%%%%%%%%%%%%%%%

\section{Starobinsky Natural\texorpdfstring{$^2$}{²} Inflation}\label{sec:model}

We consider the Jordan frame action of the $\xi$-attractors \cite{Kallosh:2013tua,Galante:2014ifa}
\begin{equation}\label{eq:SJ}
     S_\text{J}=\int d^4x \sqrt{-g_\text{J}}\left[\frac{\MP^2}{2}f(\phi)R_\text{J} -\frac{1}{2}g_\text{J}^{\mu\nu}\partial_\mu\phi\,\partial_\nu\phi - V(\phi)\right],
\end{equation}
where $\MP$ is the reduced Planck mass, $g_{\text{J}\,\mu\nu}$ the Jordan frame metric, $R_\text{J}$ the corresponding Ricci scalar, and
\begin{equation}\label{eq:model}
    f(\phi)=1+\xi F(\phi)\,, \qquad V(\phi)=\Lambda^4 F(\phi)^2\,, \qquad F(\phi)=1+\cos\left(\frac{\phi}{M}\right),
\end{equation}
with $M$ the periodicity scale and $\Lambda$ the energy scale of inflation. The case of natural inflation, $V(\phi) \propto F(\phi)$ with $f(\phi) \approx F(\phi)^{1/2}$, was already studied in \cite{Kallosh:2013tua}. Here, we consider instead the simplest choice involving only integer powers of $F(\phi)$, as typical of interaction terms in quantum field theory.

As customary, the problem can be moved to the Einstein frame via the Weyl transformation
\begin{equation}\label{eq:Weyl}
    g_{\text{E}\,\mu\nu}=\Omega^2(\phi)\, g_{\text{J}\,\mu\nu}\,, \qquad \Omega^2(\phi)=f(\phi)\,,
\end{equation}
and action \eqref{eq:SJ} becomes
\begin{equation} \label{eq:SE}
     S_\text{E} =\int d^4x \sqrt{-g_\text{E}}\left[\frac{\MP^2}{2}R_\text{E} -\frac{1}{2}\,g_\text{E}^{\mu\nu}\partial_\mu\chi\,\partial_\nu\chi - U(\phi(\chi))\right],
\end{equation}
where the scalar potential is
\begin{equation}\label{eq:U}
    U(\phi)=\frac{V(\phi)}{f(\phi)^2}=\frac{\Lambda^4 F(\phi)^2}{\left(1+\xi F(\phi)\right)^2}=\frac{\delta_\Lambda^4\MP^4\left(1+\cos x_\phi\right)^2}{\left[1+\xi\left(1+\cos x_\phi\right)\right]^2}\,,
\end{equation}
with $x_\phi=\phi/M$ and $\delta_\Lambda=\Lambda/\MP$. The canonically normalized scalar $\chi$ is defined by
\begin{equation}\label{eq:chi}
   \left( \frac{d \chi}{d \phi} \right)^2 = k(\phi)\,,
\end{equation}
with kinetic function
\begin{equation}\label{eq:k}
\begin{split}
    k(\phi) &= \frac{1}{f(\phi)}+\frac{3}{2}\MP^2\left(\frac{f'(\phi)}{f(\phi)}\right)^2 \\
            &= \frac{1}{1+\xi\left(1+\cos x_\phi\right)}+\frac{3\xi^2\sin^2 x_\phi}{2\delta_M^2\left[1+\xi\left(1+\cos x_\phi\right)\right]^2}\,,
\end{split}
\end{equation}
where $'$ represents a derivative with respect to the argument of the function and $\delta_M=M/\MP$.

\begin{figure}[t]
    \centering
    \includegraphics[width=0.5\textwidth]{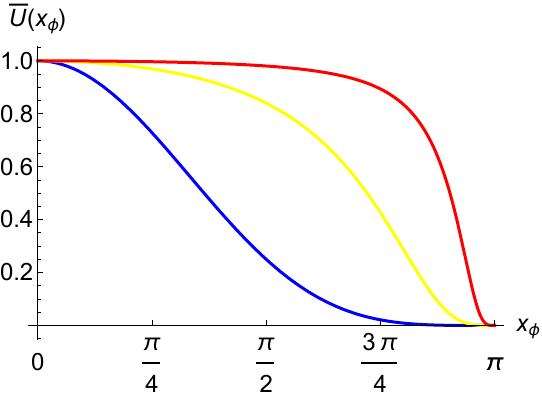}
    \caption{$\bar U \equiv U/U_0$ vs. $x_\phi$ for $\xi=0$ (blue), $\xi=5$ (yellow) and $\xi=50$ (red), independently of $M$. The graph shows only half a period, from the maximum, $x_\phi=0$, to the vacuum, $x_\phi=\pi$.}
    \label{fig:potentials}
\end{figure}

Fig. \ref{fig:potentials} shows $U(\phi)$, normalized to its maximum $U_0$ where
\begin{equation}
U_0=U(\phi=0)=\frac{4\Lambda^4}{(1+2\xi)^2} \label{eq:U0} \, ,
\end{equation}
as a function of $x_\phi$ for $\xi=0$, $5$ and $50$. In terms of $x_\phi$, such a ratio does not depend on $M$. The non-minimal coupling flattens the squared potential nearby its maximum, and the flat region widens as $\xi$ increases. Indeed, for $\xi F(\phi) \gg 1$, $U(\phi)$ develops a plateau, $U(\phi)\simeq\Lambda^4/\xi^2$. Since $U(\phi)$ is a monotonically increasing function of $F(\phi)$ for $\xi \geq 0$, its maximum always sits at $\phi=0$, contrary to the case $V(\phi) \propto F(\phi)$ (e.g. \cite{Racioppi:2024zva,Kraiko:2026nas}). For $\xi<0$, instead, the potential becomes steeper and, for $\xi\leq-1/2$, $f(\phi)$ can vanish, so that $U(\phi)$ develops a vertical asymptote. Therefore, we consider only $\xi>0$.

%\subsection{Inflationary predictions}\label{sec:NLO}
In order to derive the inflationary predictions, we first need to compute the slow-roll parameters. We define the first, second and third potential slow-roll parameters respectively as
\begin{align}
    \epsilon_U(\chi) &= \frac{\MP^2}{2}\left(\frac{U'(\chi)}{U(\chi)}\right)^2 , \label{eq:eps}\\
    \eta_U(\chi) &= \MP^2\, \frac{U''(\chi)}{U(\chi)} \,, \label{eq:eta}\\
    \xi_U^2(\chi) &= \MP^4\, \frac{U'(\chi)\,U'''(\chi)}{U(\chi)^2} \,, \label{eq:xi2}
\end{align}
where $U(\chi) \equiv U(\phi(\chi))$. The expansion of the Universe is measured in number of $e$-folds, which is given by
\begin{equation}\label{eq:Ne}
    N_e = \frac{1}{\MP^2}\int_{\chi_e}^{\chi_N} d\chi \, \frac{U(\chi)}{U'(\chi)}\,,
\end{equation}
where the field value at the end of inflation is given by $\epsilon_U(\chi_e) = 1$, while the field value $\chi_N$ at the time a given scale left the horizon is given by the corresponding $N_e$. The tensor-to-scalar ratio $r$, the scalar spectral index $n_s$ and its running $\alpha_s$ are respectively given by
\begin{align}
    r &= 16\,\epsilon_U(\chi_N)\,, \label{eq:r}\\
    n_s &= 1 + 2\,\eta_U(\chi_N) - 6\,\epsilon_U(\chi_N)\,, \label{eq:ns}\\
    \alpha_s &= 16\,\epsilon_U(\chi_N)\,\eta_U(\chi_N) - 24\,\epsilon_U^2(\chi_N) - 2\,\xi_U^2(\chi_N)\,. \label{eq:alphas}
\end{align}
Finally, the amplitude of the scalar power spectrum is
\begin{equation}\label{eq:As}
    A_s = \frac{1}{24\pi^2 \MP^4}\,\frac{U(\chi_N)}{\epsilon_U(\chi_N)} \simeq 2.1\times 10^{-9}\,,
\end{equation}
whose experimental constraint \cite{Planck:2018jri} usually fixes the energy scale of inflation. Since in general eq. \eqref{eq:chi} cannot be solved and inverted analytically, as is common practice, we use $\phi$ as the computational variable and apply the chain rule for derivatives, denoting by $\phi_e$ and $\phi_N$ the values of $\phi$ corresponding to $\chi_e$ and $\chi_N$, respectively. The full expressions of the slow-roll parameters are reported in Appendix \ref{app:full}. We now derive approximate analytical expressions, which allow us to understand the main features of the model.

For $\delta_M \gg1$, we have that inflation takes place close to the vacuum where $F(\phi)\ll1$. At the leading order in $h\equiv\pi M-\phi$, eq. \eqref{eq:model} becomes
\begin{equation}\label{eq:Higgs_limit}
    f(\phi)\simeq1+\xi_h\,\frac{h^2}{\MP^2}\,, \qquad V(\phi)\simeq\frac{\lambda}{4}\,h^4\,, \qquad \xi_h=\frac{\xi}{2\,\delta_M^2}\,, \qquad \lambda=\frac{\delta_\Lambda^4}{\delta_M^4}\,,
\end{equation}
i.e. the model reduces to Higgs-like inflation \cite{Bezrukov:2007ep}, whose predictions depend only on $\xi_h$ and $N_e$. Therefore, for $\xi\ll\delta_M^2/(4N_e)$ we recover quartic inflation\footnote{The non-minimal coupling is negligible only if $\xi F(\phi_N)\ll1$. Since in quartic inflation the field excursion is super-Planckian, $h_N=\pi M-\phi_N\simeq\sqrt{8N_e}\,\MP$, we have $F(\phi_N)\simeq h_N^2/(2M^2)\simeq4N_e/\delta_M^2$, so that $\xi\ll\delta_M^2$, i.e. $\xi_h\ll1$, is not enough.}, while for $\xi\gg\delta_M^2$ we recover the Starobinsky predictions. Such an approximation holds as long as $F(\phi_N)\ll1$, which requires $\delta_M^2\gg 4N_e$.

On the other hand, for $\delta_M<1$, we recall that the model with $\xi=0$ suffers from the $\eta$-problem \cite{Lyth:2009zz}. However, this can be avoided in the inflationary regime with a large enough $\xi$. This can be easily seen by taking the leading order expansion of eq. \eqref{eq:eta} nearby $\phi=0$:
\begin{equation}\label{eq:eta_exp}
    \eta_U(\phi) \simeq -\frac{1}{\delta_M^2}+\frac{12\,\xi^2+\left(3-4\xi\right)\delta_M^2}{4\,\delta_M^4\left(1+2\xi\right)}\,\left(\frac{\phi}{M}\right)^2 \simeq -\frac{1}{\delta_M^2}+\frac{3\,\xi}{2\,\delta_M^4}\,\left(\frac{\phi}{M}\right)^2\, ,
\end{equation}
where in the last step we assumed $\delta_M \ll 1$ and $\xi \gg 1$. In order to estimate how large $\xi$ must be in order to avoid the $\eta$-problem, first we evaluate the value $\phi_\eta$ at which $|\eta_U|=1$. Using the last expression in eq. \eqref{eq:eta_exp}, we obtain
\begin{equation}\label{eq:phi_eta}
    \phi_\eta \simeq \sqrt{\frac{2}{3}}\,\frac{\delta_M^2\MP}{\sqrt{\xi}}\,,
\end{equation}
for $\delta_M \ll 1$. Such a value is very close to 0 for $\delta_M \ll 1$ or $\xi \gg 1$. The maximum number of $e$-folds of slow-roll inflation is obtained for $\phi_N = \phi_\eta$. Using eqs. \eqref{eq:k}, \eqref{eq:U} and \eqref{eq:Ne} and the chain rule, the number of $e$-folds becomes
\begin{equation}\label{eq:Ne_x}
    N_e=\frac{1}{4}\left[3\xi\cos x_\phi-3\ln\left[1+\xi\left(1+\cos x_\phi\right)\right]-4\delta_M^2\ln\sin\frac{x_\phi}{2}\right]_{x_{\phi_e}}^{x_{\phi_N}},
\end{equation}
where $x_{\phi_e}=\phi_e/M$ and $x_{\phi_N}=\phi_N/M$. Inserting eq. \eqref{eq:phi_eta} into eq. \eqref{eq:Ne_x} and keeping only the leading order terms in $\xi$ and $\delta_M$ (and approximating the end of inflation with $x_{\phi_e} \simeq \pi$), we obtain
\begin{equation}\label{eq:Nmax}
    N_\text{max} \simeq \frac{3}{4}\left[2\xi-\ln\left(1+2\xi\right)\right]\,,
\end{equation}
which does not depend on the actual value of $\delta_M$. Requiring $N_\text{max} \geq N_e$ gives
\begin{equation}\label{eq:ximin}
    \xi \gtrsim \xi_\text{min} \simeq \frac{2}{3}N_e+\frac{1}{2}\ln\left(\frac{4}{3}N_e\right) ,
\end{equation}
i.e. $\xi_\text{min} \simeq 36$ $(42)$ for $N_e=50$ $(60)$. We will see later in Fig. \ref{fig:results:fixed:M} that such an estimate is confirmed by the numerical computations.

We know by construction that for $\xi \to +\infty$ the predictions are the ones of Starobinsky inflation. Let us see how the predictions behave close to the strong coupling limit.
Assuming that the second term in eq. \eqref{eq:k} dominates, i.e. when
\begin{eqnarray}
    \xi &\gg& \delta_M^2 \qquad \text{away from the stationary points,} \label{eq:cond_plateau}\\
    \sin^2 x_\phi &\gg& \frac{2\,\delta_M^2}{3\,\xi^2}\left[1+\xi\left(1+\cos x_\phi\right)\right] \qquad \text{nearby the stationary points,} \label{eq:cond_stationary}
\end{eqnarray}
where $\phi=0$ and $\phi=\pi M$ are the stationary points of $F(\phi)$, the solution of eq. \eqref{eq:chi} can be approximated as
\begin{equation}\label{eq:chi_F}
    \chi\simeq\sqrt{\frac{3}{2}}\,\MP\left[\ln\left(1+\xi F(\phi)\right)+\frac{\delta_M^2}{6\xi}\,\ln\frac{2\xi F(\phi)}{2-F(\phi)}\right] \, ,
\end{equation}
where we have used eq. \eqref{eq:model} and the properties of trigonometric functions, and the integration constant has been chosen in order to easily obtain the Starobinsky limit. Such an approximation fails close to the stationary points, where eq. \eqref{eq:cond_stationary} is violated. As long as we remain on the plateau and far from its maximum, i.e. $\xi F(\phi) \gg 1$ and $F(\phi) \ll 2$, eq. \eqref{eq:chi_F} can be inverted approximately as
\begin{equation}\label{eq:F_inv}
    F(\phi)\simeq\frac{e^{\sqrt{\frac{2}{3}}\frac{\chi}{\MP}}}{\xi}\left(1-\frac{\delta_M^2}{6\xi}\sqrt{\frac{2}{3}}\frac{\chi}{\MP}\right)  \,,
\end{equation}
and the Einstein frame potential \eqref{eq:U} can be easily approximated as
\begin{equation}\label{eq:U_approx}
    U(\chi)\simeq\frac{\Lambda^4}{\xi^2}\left[1-2\,e^{-\sqrt{\frac{2}{3}}\frac{\chi}{\MP}}\left(1+\frac{\delta_M^2}{6\xi}\sqrt{\frac{2}{3}}\frac{\chi}{\MP}\right)\right] ,
\end{equation}
i.e. the Starobinsky plateau plus a correction proportional to $\delta_M^2/\xi$. Notice that, while $U(\phi)$ decreases from the maximum at $\phi=0$ to the vacuum at $\phi=\pi M$, $U(\chi)$ increases with $\chi$. Since the field redefinition \eqref{eq:chi} leaves us free to choose both the sign of $d\chi/d\phi$ and the integration constant, without affecting the physical predictions, we have made these choices so that the standard expansion of Starobinsky inflation is easily recovered (cf. eq. \eqref{eq:U_approx}). The number of $e$-folds is then
\begin{equation}\label{eq:Ne_approx}
    N_e\simeq\frac{3}{4}\,e^{\sqrt{\frac{2}{3}}\frac{\chi_N}{\MP}}\left[1-\frac{\delta_M^2}{6\xi}\left(\sqrt{\frac{2}{3}}\frac{\chi_N}{\MP}-2\right)\right] ,
\end{equation}
and the observables read
\begin{align}
    n_s &\simeq 1-\frac{2}{N_e}+\frac{3}{2N_e^2}\left[\ln N_e-\frac{5}{6}\,\frac{\delta_M^2}{\xi}\right] , \label{eq:ns_LO}
    \\
    r &\simeq \frac{12}{N_e^2}\left(1+\frac{\delta_M^2}{3\xi}\right) , \label{eq:r_LO}
    \\
    \alpha_s &\simeq -\frac{2}{N_e^2}+\frac{3}{N_e^3}\left[\ln N_e-\frac{5}{6}\,\frac{\delta_M^2}{\xi}\right] , \label{eq:alphas_LO}
    \\
    A_s &\simeq \frac{\delta_\Lambda^4 N_e^2}{18\pi^2\xi^2}\left(1-\frac{\delta_M^2}{3\xi}\right) , \label{eq:As_LO}
\end{align}
where we have used the large $N_e$ approximation and the first order correction in $\delta_M$. We see that the Starobinsky limit is reached when
\begin{equation}\label{eq:xi_large_M}
    \xi \gg \delta_M^2 = \frac{M^2}{\MP^2}\,,
\end{equation}
independently of $N_e$, in agreement with the Higgs-like limit in eq. \eqref{eq:Higgs_limit}. Therefore, eqs. \eqref{eq:ns_LO}-\eqref{eq:As_LO} are valid for $\xi \gg \max\left(\xi_\text{min},\delta_M^2\right)$. 
When $\xi$ does not satisfy the aforementioned constraint, the predictions either follow the standard natural$^2$ inflation predictions (if $\xi \ll 1$) or the Higgs-like ones (if $\delta_M^2 \gg 4N_e$), or need to be computed numerically (e.g. for $\xi \sim N_e$), as done in the next section.

%%%%%%%%%%%%%%%%%%%%%%%%%%%%%%%%%%%%%%%%%%%%%%%%%%%%%%%%%%%%%%%%%%%%%%%%%%%%%%%%%%%%%%%%

\section{Numerical results}\label{sec:results}

\begin{figure}[t]
    \centering
    \includegraphics[width=1\textwidth ]{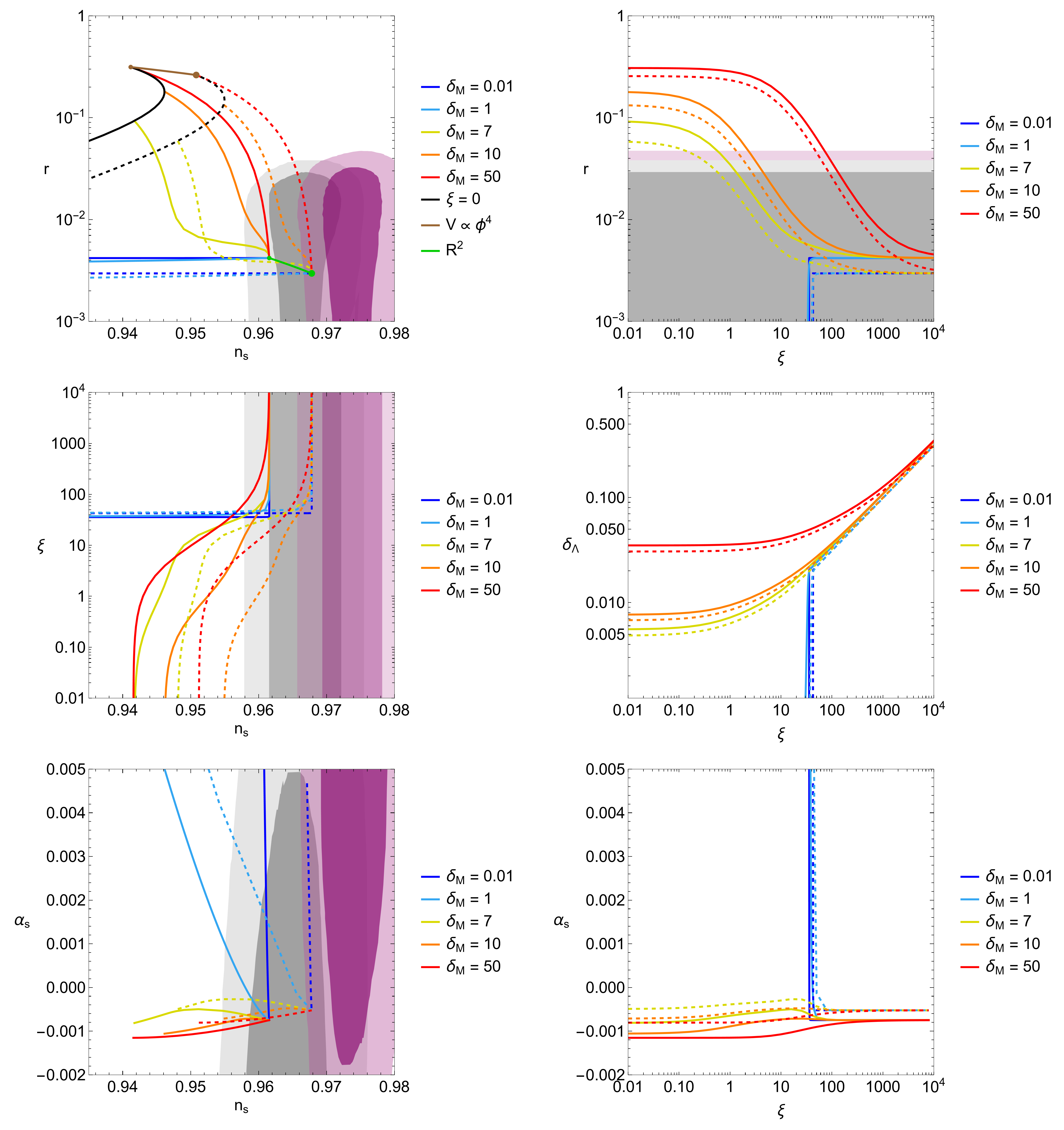}
    \caption{$r$ vs. $n_s$ (up, left), $r$ vs. $\xi$ (up, right), $\xi$ vs. $n_s$ (center, left), $\delta_\Lambda$ vs. $\xi$ (center, right), $\alpha_s$ vs. $n_s$ (down, left) and $\alpha_s$ vs. $\xi$ (down, right) for $N_e=50$ (continuous) and $N_e=60$ (dashed) with $\delta_M=0.01$ (blue), $1$ (light blue), $7$ (yellow), $10$ (orange) and $50$ (red). The black line shows the predictions of the minimally coupled case, $\xi=0$, while the brown and green lines connect the predictions for $N_e=50$ (small dot) and $N_e=60$ (large dot) of quartic inflation, $V\propto\phi^4$, and Starobinsky ($R^2$) inflation, respectively. In the $r$ vs. $n_s$ panel, contours display the $1\sigma$ and $2\sigma$ constraints from the data combinations of the BICEP/\emph{Keck} \cite{BICEP:2021xfz} (gray) and ACT \cite{AtacamaCosmologyTelescope:2025nti} (purple) collaborations, while in the $r$ vs. $\xi$ and $\xi$ vs. $n_s$ panels the shaded bands show the corresponding bounds on $r$ and $n_s$, respectively. In the $\alpha_s$ vs. $n_s$ panel, contours display the $1\sigma$ and $2\sigma$ constraints from the data combinations of the Planck \cite{Planck:2018vyg} (gray) and ACT \cite{AtacamaCosmologyTelescope:2025nti} (purple) collaborations.}
    \label{fig:results:fixed:M}
\end{figure}

\begin{figure}[t]
    \centering
    \includegraphics[width=1\textwidth ]{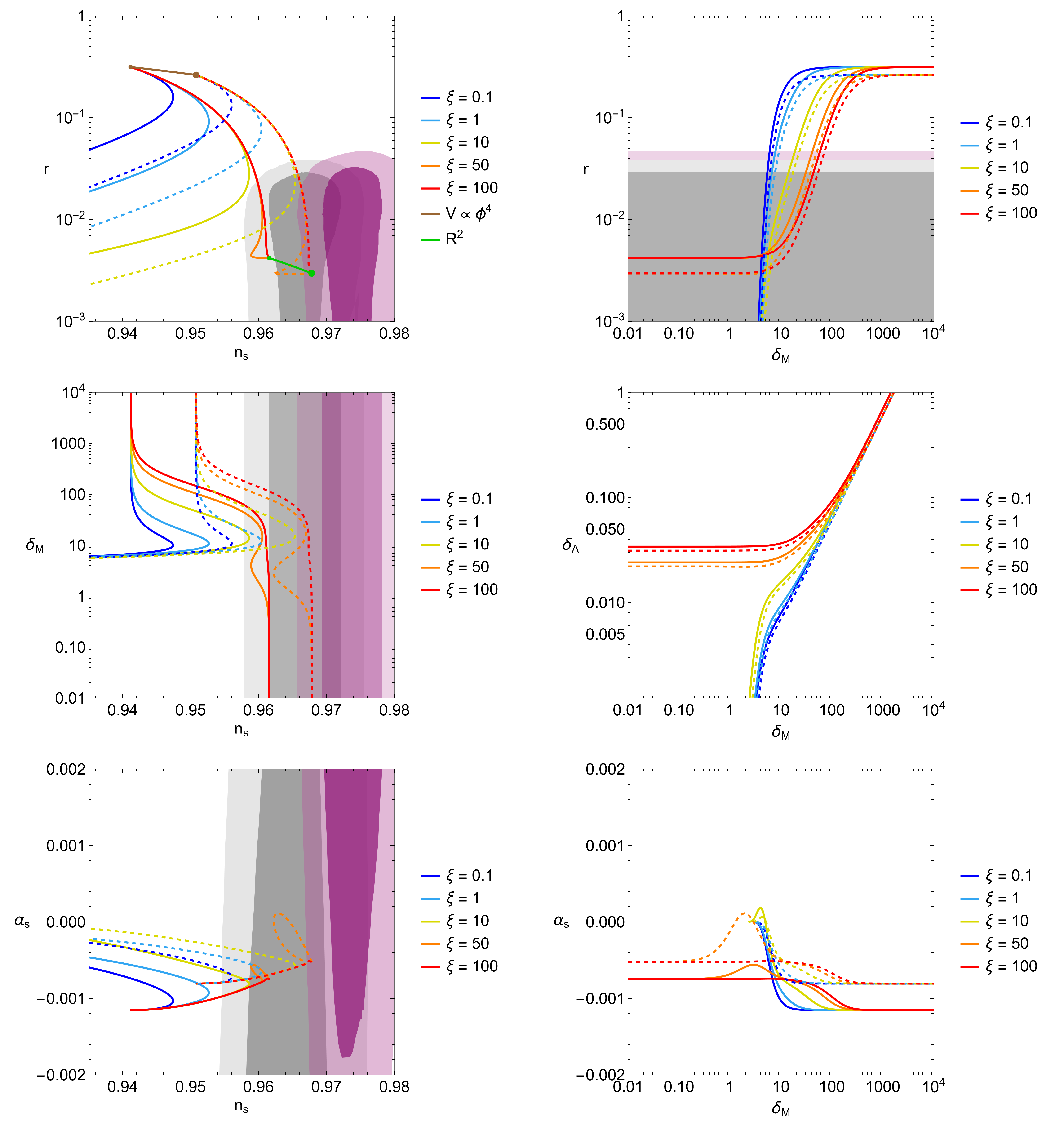}
    \caption{$r$ vs. $n_s$ (up, left), $r$ vs. $\delta_M$ (up, right), $\delta_M$ vs. $n_s$ (center, left), $\delta_\Lambda$ vs. $\delta_M$ (center, right), $\alpha_s$ vs. $n_s$ (down, left) and $\alpha_s$ vs. $\delta_M$ (down, right) for $N_e=50$ (continuous) and $N_e=60$ (dashed) with $\xi=0.1$ (blue), $1$ (light blue), $10$ (yellow), $50$ (orange) and $100$ (red). The brown and green lines are as in Fig. \ref{fig:results:fixed:M}. Contours are the same as in Fig. \ref{fig:results:fixed:M}.}
    \label{fig:results:fixed:xi}
\end{figure}

The numerical predictions are given in Figs. \ref{fig:results:fixed:M} and \ref{fig:results:fixed:xi}, where we show $r$, $n_s$, $\alpha_s$ and $\delta_\Lambda$ for fixed $M$ and variable $\xi$, and for fixed $\xi$ and variable $M$, respectively, with $N_e=50$ (continuous) and $N_e=60$ (dashed). The predictions are compared with the $1\sigma$ and $2\sigma$ constraints from the data combinations of the BICEP/\emph{Keck} \cite{BICEP:2021xfz} and ACT \cite{AtacamaCosmologyTelescope:2025nti} collaborations in the $r$ vs. $n_s$ plane\footnote{The contours in the $r$ vs. $n_s$ plane are drawn assuming negligible running, which does not significantly affect our results, since most of the allowed predictions exhibit $|\alpha_s| \lesssim 10^{-3}$.}, and of the Planck \cite{Planck:2018vyg} and ACT \cite{AtacamaCosmologyTelescope:2025nti} collaborations in the $\alpha_s$ vs. $n_s$ plane.

As shown in Fig. \ref{fig:results:fixed:M}, for large $\xi$ all the predictions converge to the Starobinsky ones, in agreement with eqs. \eqref{eq:ns_LO}-\eqref{eq:alphas_LO}, also for $M \leq \MP$. In such a case, the lines start only at $\xi \simeq 36$ $(42)$, independently of $M$, in agreement with eq. \eqref{eq:ximin}. Just above such a value, $n_s$ drops quickly while $r$ remains close to its Starobinsky value and $\alpha_s$ grows, because $\phi_N$ sits nearby the maximum of the potential. For $M \geq 7\,\MP$ there is no $\eta$-problem and the predictions exist for any $\xi$: they start from the minimally coupled ones (black line), close to quartic inflation for $M \gg \MP$, and approach the Starobinsky ones more slowly for larger $M$, in agreement with eq. \eqref{eq:xi_large_M}. At large $\xi$, $\delta_\Lambda$ grows as $\sqrt{\xi}$, following eq. \eqref{eq:As_LO}, and it is always smaller than 1, ensuring that the scale $\Lambda$ is sub-Planckian in the whole parameter space of Fig. \ref{fig:results:fixed:M}.
The predictions enter the $2\sigma$ BICEP/\emph{Keck} region for $N_e=50$, and reach the $1\sigma$ BICEP/\emph{Keck} region for $N_e \gtrsim 51$ and the $2\sigma$ ACT one for $N_e \gtrsim 58$. Away from $\xi_\text{min}$, such predictions are compatible with Planck also in the $\alpha_s$ vs. $n_s$ plane for both values of $N_e$, and with ACT at $2\sigma$ only for $N_e=60$.

As shown in Fig. \ref{fig:results:fixed:xi}, for $M \gg \MP$ all the predictions converge to the quartic ones, as expected from the Higgs-like limit in eq. \eqref{eq:Higgs_limit}, since $\xi_h \to 0$. By decreasing $M$, for $\xi<\xi_\text{min}$ ($\xi=0.1, 1, 10$) the $\eta$-problem drives the predictions out of the plotted range for $M$ of a few $\MP$, while for $\xi>\xi_\text{min}$ ($\xi=50, 100$) they converge to the Starobinsky ones for $M \lesssim \MP$.

\begin{figure}[t]
    \centering
    \includegraphics[width=0.7\textwidth]{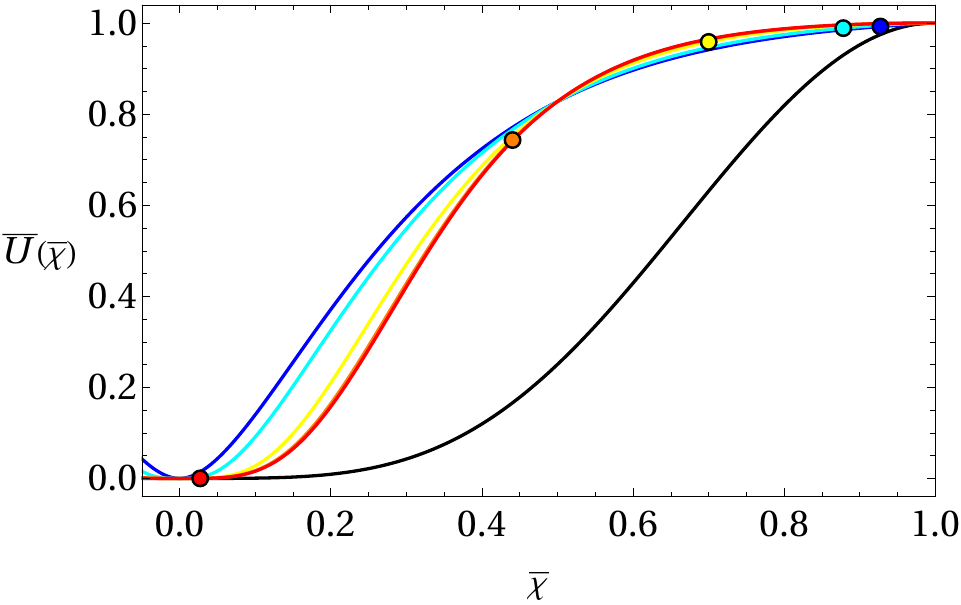}
    \caption{$\bar U \equiv U/U_0$ vs. $\bar\chi \equiv \underline{\chi}/\underline{\chi}(\phi=0)$, for $\xi=50$ and $\delta_M=0.1$ (blue), $3.5$ (cyan), $12.5$ (yellow), $40$ (orange) and $1000$ (red), and for $\xi=0$ (black), for which $\bar U=\sin^4(\pi\bar\chi/2)$ independently of $\delta_M$. The bullets correspond to $\phi_N$ for $N_e=50$.}
    \label{fig:knee}
\end{figure}

For $\xi=50$, the predictions exhibit a knee: by increasing $M$ from the Starobinsky limit, $n_s$ first decreases, down to $n_s \simeq 0.959$ at $M \simeq 4\,\MP$ for $N_e=50$ ($n_s \simeq 0.962$ at $M \simeq 3\,\MP$ for $N_e=60$), with $r$ almost constant, and then increases again together with $r$. In order to understand this behavior it is convenient to study Fig. \ref{fig:knee}, where we plot $\bar U = U/U_0$, the Einstein frame potential normalized to its maximum value $U_0$ defined in eq. \eqref{eq:U0}, as a function of $\bar\chi \equiv \underline{\chi}/\underline{\chi}(\phi=0)$, where $\underline{\chi}$ is the solution\footnote{In terms of the approximation in eq. \eqref{eq:chi_F} we have
\begin{equation*}
    \underline{\chi} \simeq \chi+\sqrt{\frac{3}{2}}\,\MP\,\frac{\delta_M^2}{6\xi}\left(1+\ln\frac{12\,\xi}{\delta_M^2}\right)=\sqrt{\frac{3}{2}}\,\MP\left[\ln\left(1+\xi F(\phi)\right)+\frac{\delta_M^2}{6\xi}\left(1+\ln\frac{24\,\xi^2F(\phi)}{\delta_M^2\left(2-F(\phi)\right)}\right)\right] .
\end{equation*}
} of eq. \eqref{eq:chi} such that $U=0$ takes place when $\underline{\chi}=0$ (i.e. $\underline{\chi}(\phi=\pi M)=0$) and therefore the maximum of $U$ takes place at $\underline{\chi}(\phi=0)$. The maximum of the potential is a rounded hilltop whose width grows with $M$: for intermediate $M$ it reaches $\phi_N$ and lowers $n_s$, while for larger $M$ its curvature becomes negligible. This happens because $\xi=50$ is of the order of $N_e$, beyond the validity of the approximations of Section \ref{sec:model}. The knee is deeper for $N_e=60$, since $\xi=50$ is closer to $\xi_\text{min}$, and absent for $\xi=100$. 

Finally, $\delta_\Lambda \simeq 0.025$ $(0.035)$ for $\xi=50$ $(100)$ and $M \lesssim 10\,\MP$, while it grows linearly with $M$ in the quartic regime, in agreement with eq. \eqref{eq:Higgs_limit}, reaching $\delta_\Lambda \simeq 1$ at $M \simeq 1.5\times 10^3\,\MP$. The running remains small, $|\alpha_s| \lesssim 1.2\times 10^{-3}$, interpolating between the Starobinsky value $-2/N_e^2$ and the quartic one $-3/N_e^2$.

%%%%%%%%%%%%%%%%%%%%%%%%%%%%%%%%%%%%%%%%%%%%%%%%%%%%%%%%%%%%%%%%%%%%%%%%%%%%%%%%%%%%%%%%

\section{Conclusions}\label{sec:conclusion}

We studied Starobinsky natural$^2$ inflation, a realization of natural inflation within the class of the $\xi$-attractors. The $\eta$-problem for a sub-Planckian $M$ is solved by $\xi \gtrsim \xi_\text{min} \simeq 2N_e/3$ (a more precise estimate is given in eq. \eqref{eq:ximin}), independently of $M$. As expected, for $\xi \to \infty$, the model reproduces Starobinsky inflation regardless of $M$, with corrections of order $\delta_M^2/\xi$ for $\xi \gg \max\left(\xi_\text{min},\delta_M^2\right)$, leading to larger $r$ and smaller $n_s$ away from the attractor limit. For $\delta_M^2 \gg 4N_e$, the model reduces to Higgs-like inflation, behaving like quartic inflation for $\xi \ll \delta_M^2/(4N_e)$ and like Starobinsky inflation for $\xi \gg \delta_M^2$. 
At fixed $\xi>\xi_\text{min}$, by increasing $M$ the predictions move from the Starobinsky ones to the quartic ones, exhibiting, for $\xi$ close to $\xi_\text{min}$, a knee at $M$ of a few $\MP$, where the rounded maximum of the potential lowers $n_s$.
Agreement with the constraints from the BICEP/\emph{Keck} collaboration can be achieved at $1\sigma$ for $N_e \gtrsim 51$, while agreement with the constraints from the ACT collaboration is possible only at $2\sigma$ for $N_e \gtrsim 58$.

Such a scenario is particularly attractive if the CMB-BAO tension \cite{Ferreira:2025lrd,Balkenhol:2025wms} is solved in favor of the first, or if the post-inflationary evolution allows for $N_e \sim 70$ (e.g. \cite{Drees:2025ngb,Zharov:2025zjg}).

%%%%%%%%%%%%%%%%%%%%%%%%%%%%%%%%%%%%%%%%%%%%%%%%%%%%%%%%%%%%%%%%%%%%%%%%%%%%%%%%%%%%%%%%
%%%%%%%%%%%%%%%%%%%%%%%%%%%%%%%%%%%%%%%%%%%%%%%%%%%%%%%%%%%%%%%%%%%%%%%%%%%%%%%%%%%%%%%%

\section*{Note}
This article is partially based on the MSc thesis of M. Curia \cite{TesiMario}.

\acknowledgments
%%%%%%%%%%%%%%%%%%%%%%%%%%%%%%%%%%%%%%%%%%%%%%%%%%%%%%%%%%%%%%%%%%%%%%%%%%%%%%%%%%%%%%%%
This work was supported by the Estonian Research Council grants TARISTU24-TK10 and TARISTU24-TK3, and by the CoE program TK202 ``Foundations of the Universe''.

%%%%%%%%%%%%%%%%%%%%%%%%%%%%%%%%%%%%%%%%%%%%%%%%%%%%%%%%%%%%%%%%%%%%%%%%%%%%%%%%%%%%%%%%

\appendix

\section{Full expressions}\label{app:full}

In this appendix we report the full expressions of the slow-roll parameters of our model. By inserting eq. \eqref{eq:model} into eqs. \eqref{eq:k}, \eqref{eq:U} and \eqref{eq:eps}, we obtain the first potential slow-roll parameter
\begin{equation}\label{eq:eps_x}
    \epsilon_U(x_\phi)=\frac{4\sin^2 x_\phi}{\left(1+\cos x_\phi\right)^2\left\{2\delta_M^2\left[1+\xi\left(1+\cos x_\phi\right)\right]+3\xi^2\sin^2 x_\phi\right\}}\,.
\end{equation}
Analogously, the second potential slow-roll parameter is
\begin{equation}\label{eq:eta_full}
\begin{aligned}
\eta_U(x_\phi) =\, & \Bigg(-18\xi\left((\xi-1)\xi + \delta_M^2(4+5\xi)\right) \\
& - 2 \left(3 \xi^3 + 2 \delta_M^2 (8+\xi(29+32\xi))\right) \cos x_\phi \\
& - 8 \left(-3 (\xi-1)\xi^2 + \delta_M^2(4+\xi(7+5\xi))\right) \cos 2x_\phi \\
& + 3\xi \left(-4 \delta_M^2 + 3 \xi^2\right) \cos 3x_\phi \\
& + 2 \left(\delta_M^2 - 3 (\xi-1)\right)\xi^2 \cos 4x_\phi
- 3 \xi^3 \cos 5x_\phi\Bigg)
\\
& \bigg/ \left(4\left(1+\cos x_\phi\right)^2\left\{2\delta_M^2\left[1+\xi\left(1+\cos x_\phi\right)\right]+3\xi^2\sin^2 x_\phi\right\}^2\right),
\end{aligned}
\end{equation}
while the third one is
\begin{equation}\label{eq:xi2_full}
\begin{aligned}
\xi_U^2(x_\phi) =\, & \bigg(
630 (-3 + \xi) \xi^5
- 48 \delta_M^2 \xi^2 \big( 28 + 3 \xi (67 + \xi (77 + 20 \xi)) \big) \\
&\qquad + 32 \delta_M^4 \big( -16 + \xi (-154 + 3 \xi (-72 + 7 \xi (-1 + 4 \xi))) \big) \\
&\qquad + 2 \Big( 63 \xi^6
+ 64 \delta_M^4 \big( -8 + \xi(-26 - 39 \xi + 24 \xi^3) \big) \\
&\qquad\quad - 6 \delta_M^2 \xi^2 \big(128 + 3 \xi (192 + \xi (323 + 148 \xi)) \big) \Big) \cos x_\phi \\
&\qquad - 8 \Big( 126 (-3 + \xi) \xi^5
+ 3 \delta_M^2 \xi^2 \big(-32 + 9 \xi (-35 + 3 \xi (-7 + 4 \xi)) \big) \\
&\qquad\quad + 2 \delta_M^4 \big( -32 + \xi(-272 + 3 \xi (-128 + \xi (-29 + 20 \xi))) \big) \Big) \cos 2x_\phi \\
&\qquad + 4 \Big( -63 \xi^6
+ 3 \delta_M^2 \xi^2 \big(128 + \xi (480 + \xi (717 + 172 \xi)) \big) \\
&\qquad\quad + 16 \delta_M^4 \big(16 + \xi (52 + \xi (81 + 8(1 - 5\xi)\xi)) \big) \Big) \cos 3x_\phi \\
&\qquad + 8 \xi \Big( 63 (-3 + \xi) \xi^4
+ \delta_M^4 \big( 72 - 4 \xi (-24 + \xi(19 + 52 \xi)) \big) \\
&\qquad\quad + 6 \delta_M^2 \xi \big( 12 + \xi (33 + \xi(111 + 92 \xi)) \big) \Big) \cos 4x_\phi \\
&\qquad + 4 \xi^2 \Big( 45 \xi^4
- 16 \delta_M^4 \big( 3 + 8 \xi (1 + \xi) \big) \\
&\qquad+ 3 \delta_M^2 \xi \big( 96 + \xi (231 + 260 \xi) \big) \Big) \cos 5x_\phi \\
&\qquad - 8 \xi^3 \Big( 18 (-3 + \xi) \xi^2 + 2 \delta_M^4 (7 + 4 \xi) \\
&\qquad- 3 \delta_M^2 (21 + \xi(51 + 44 \xi)) \Big) \cos 6x_\phi \\
&\qquad + 9 \xi^4 \Big( -7 \xi^2 + 4 \delta_M^2 (7 + 4\xi) \Big) \cos 7x_\phi \\
&\qquad + 18 (-3 + \xi) \xi^5 \cos 8x_\phi
+ 9 \xi^6 \cos 9x_\phi
\bigg) \\[1mm]
&\quad \bigg/ \Big(16\left(1+\cos x_\phi\right)^3\left\{2\delta_M^2\left[1+\xi\left(1+\cos x_\phi\right)\right]+3\xi^2\sin^2 x_\phi\right\}^4\Big).
\end{aligned}
\end{equation}
The full expressions for $r$, $n_s$ and $\alpha_s$ follow from eqs. \eqref{eq:eps_x}-\eqref{eq:xi2_full} and \eqref{eq:r}-\eqref{eq:alphas}.

\bibliographystyle{JHEP}
\bibliography{references}

\end{document}